\pdfoutput=1
\documentclass[runningheads]{llncs}

\usepackage[T1]{fontenc}
\usepackage{graphicx}
\usepackage{booktabs}
\usepackage[table]{xcolor}
\usepackage{pifont}
\definecolor{derF}{HTML}{DFE9F4}\definecolor{humF}{HTML}{F3DCE8}\definecolor{artF}{HTML}{E1F1E3}
\newcommand{\bdg}[1]{{\ding{\numexpr201+#1\relax}}}
\definecolor{artB}{HTML}{228833}\definecolor{noC}{HTML}{8A8A8A}
\newcommand{\yes}{\textcolor{artB}{\ding{51}}}
\newcommand{\no}{\textcolor{noC}{\ding{55}}}
\newcommand{\bigyes}{\textcolor{artB}{\ding{52}}}
\usepackage{flafter}

\usepackage{array}
\usepackage{xspace}
\usepackage[numbers,sort&compress]{natbib}

\usepackage{inconsolata}
\usepackage{underscore}
\usepackage{url}
\makeatletter
\g@addto@macro\UrlBreaks{\do\-}
\DeclareUrlCommand{\tool@inner}{\urlstyle{tt}}
\DeclareRobustCommand{\tool}{\tool@inner}
\makeatother

\usepackage{hyperref}

\newcommand{\system}{GitHubAD\xspace}

\begin{document}

\title{\system: A Full-History Test Collection for Tracing Vulnerabilities to Their Fixing Commits}
\titlerunning{\system}

\author{Guanqun Yang\orcidID{0000-0002-3354-1132}\thanks{Corresponding author.} \and
Jiangrui Zheng\orcidID{0009-0004-0219-7908} \and
Yingming Zhou\orcidID{0009-0003-4937-2622} \and
Xueqing Liu\orcidID{0000-0002-3884-1783}}
\authorrunning{G. Yang et al.}
\institute{Stevens Institute of Technology, Hoboken, NJ, USA\\
\email{guanqun.yang@outlook.com}, \email{\{jzheng36,yzhou136,xliu127\}@stevens.edu}}

\maketitle

\begin{abstract}
Patch tracing ranks the commits of a software repository to find the commit that fixes a disclosed vulnerability, identified by its Common Vulnerabilities and Exposures (CVE) number.
Security tools need this commit to decide whether a software version contains the fix, yet most GitHub security advisories do not link it.
Released collections keep only fixing commits or a sample of candidates.
None holds the full history of its repositories.
We present \system, a test collection that freezes the default-branch history of the 2,816 repositories of 8,401 CVEs.
It releases vectors for 15,394,045 commits, keyword scores, a candidate shortlist per CVE, six archived runs, and corpus audits.
With these files, methods can be compared on identical inputs without cloning a repository or encoding a commit.
A human label check of 218 CVE-commit pairs estimates that 92.28\% of recorded fix commits fix their CVE.
On all 8,401 CVEs, the state-of-the-art PatchHolmes method ranks a recorded fix first for 64.27\% of CVEs, although its first-phase shortlist holds one for 93.86\%.
Five of the six runs also fail more often in repositories with more than 5,000 commits, the long histories that capped collections shorten.
Data and code are available at \href{https://doi.org/10.5281/zenodo.23753278}{\nolinkurl{doi:10.5281/zenodo.23753278}}.

\end{abstract}

\section{Introduction}
\label{sec:introduction}

\begin{figure}[tp]
\centering
\includegraphics{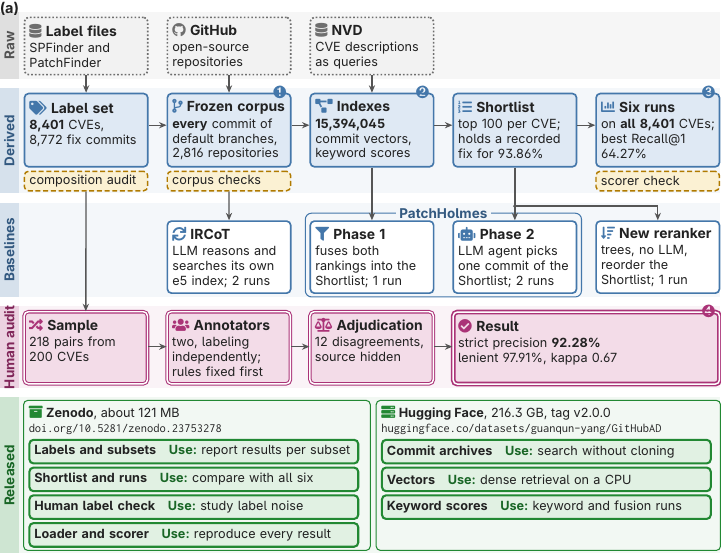}\par\smallskip
{\fontfamily{Inter-LF}\selectfont\fontsize{6.8}{8.1}\selectfont\setlength{\tabcolsep}{0pt}%
\begin{tabular}{@{}>{\raggedright\arraybackslash}p{1.92cm}>{\centering\arraybackslash}p{0.95cm}>{\centering\arraybackslash}p{0.88cm}%
>{\centering\arraybackslash}p{1.25cm}>{\centering\arraybackslash}p{1.30cm}>{\centering\arraybackslash}p{1.45cm}%
>{\centering\arraybackslash}p{1.75cm}>{\centering\arraybackslash}p{1.20cm}>{\centering\arraybackslash}p{1.50cm}@{}}
\toprule
\textbf{(b)} & \multicolumn{2}{c}{Size} & \multicolumn{3}{c}{Also in some prior resources} & \multicolumn{3}{c}{\textbf{Complete only in \system}} \\
\cmidrule(lr){2-3}\cmidrule(lr){4-6}\cmidrule(l){7-9}
 & & & \cellcolor{derF}Commit & \cellcolor{humF}Human & & \cellcolor{derF}Commits & \cellcolor{derF} & \cellcolor{derF}Run \\
Resource & CVEs & Repos. & \cellcolor{derF}text \bdg{1} & \cellcolor{humF}check \bdg{4} & License & \cellcolor{derF}stored \bdg{1} & \cellcolor{derF}Vectors \bdg{2} & \cellcolor{derF}outputs \bdg{3} \\
\midrule
CVEfixes~\citep{Bhandari2021CVEfixesAutomatedCollection} & 5,365 & 1,754 & \yes & \no & CC BY 4.0 & fixes only & \no & \no \\
PatchFinder~\citep{Li2024PatchFinderTwoPhaseApproach} & 4,789 & 532 & tokenized & \no & GPL-3.0\textsuperscript{a} & top 100 & \no & 480 CVEs \\
MoreFixes~\citep{Akhoundali2024MoreFixesLargeScaleDataset} & 26,617 & 6,945 & \yes & 712 pairs\textsuperscript{b} & CC BY 4.0 & fixes only & \no & \no \\
SPFinder~\citep{Zheng2026SPFinderImprovingContext} & 5,817 & 2,514 & \no & \no & none & IDs only & \no & \no \\
CVEVC~\citep{Storhaug2026FaviaForensicAgent} & 11,918 & 3,708 & \yes & \no & unstated & fixes + 5,000 & \no & 1,252 CVEs \\
SPectre~\citep{Zhang2026OneNotEnough} & 6,053 & 2,696 & \no & 300 CVEs & CC BY 4.0 & IDs only & \no & 300 CVEs \\
\midrule
\rowcolor{artF}\textbf{\system} & 8,401 & 2,816 & \yes & 200 CVEs & CC BY 4.0\textsuperscript{c} & \textbf{full history} & \bigyes & \textbf{8,401 CVEs} \\
\bottomrule
\end{tabular}
\par\smallskip
\begin{minipage}{\textwidth}\fontsize{6.3}{7.5}\selectfont
We counted CVEVC CVEs and run outputs, SPFinder CVEs, and SPectre repositories in the released files, and took other counts from each paper.
\textsuperscript{a}License of the code repository. No data license is stated.
\textsuperscript{b}Joint review by two authors to set a score threshold.
\textsuperscript{c}Our data. Code: MIT. PatchFinder labels: GPL-3.0. Commits: their repository's license.
\end{minipage}\par}
\caption{(a)~How \system was built and released (Sections~\ref{sec:collection} to~\ref{sec:availability}). Borders mark raw inputs (dotted), derived files (solid), scripted checks (dashed), the human audit (double), and released files (thick). White boxes show the methods behind the six runs, namely IRCoT~\citep{Trivedi2023InterleavingRetrievalChainofThoughta}, the two phases of PatchHolmes~\citep{Yang2026PatchHolmesAgenticPatch}, and the new reranker. (b)~Released resources for patch tracing, by year. Bold marks a property only \system has for all its CVEs. A badge such as \bdg{2} names the box in (a) that produces the column.}
\label{fig:overview}
\end{figure}

A publicly disclosed software vulnerability receives a CVE record, a public identifier with a short text that describes the flaw.
Security tools need each CVE's fixing commit to decide whether a software version already contains the fix~\citep{Dunlap2024VFCFinderPairingSecurity}.
A version number alone cannot show this, because Linux distributions such as Debian and Red Hat backport fixes into the older versions they ship~\citep{DebianDebianSecurity,SecurityBackportingPractice}.
One might expect the experts who disclose a vulnerability to point to its fix.
Yet a study of 9,764 GitHub security advisories, the public notices that describe vulnerabilities, found that 63.08\% lack a link to the fixing commit~\citep{Dunlap2024VFCFinderPairingSecurity}.
The link is also hard to recover, because a CVE record describes the flaw and the fix may never mention the CVE.
For example, the description of CVE-2023-38699 says that a call with \tool{verify=False} disables SSL certificate checks.
Its fix is a commit with the message ``Update \tool{dremio_handler.py}'' that removes this argument.
Only the code of the commit shares words with the description.
Patch tracing treats the search for this commit as a retrieval task~\citep{Tan2021LocatingSecurityPatchesa,Hommersom2024AutomatedMappingVulnerability,Li2024PatchFinderTwoPhaseApproach,Zheng2026SPFinderImprovingContext}.
The CVE description is the query, the commits of the affected repository are the documents, and a commit is relevant when it fixes the CVE.

No released test collection for patch tracing stores the full history of each repository's default branch (Fig.~\ref{fig:overview}b).
Most keep only the fixing commits or their identifiers~\citep{Bhandari2021CVEfixesAutomatedCollection,Akhoundali2024MoreFixesLargeScaleDataset,Zhang2026OneNotEnough}.
CVEVC, the closest one, adds at most 5,000 random other commits per repository~\citep{Storhaug2026FaviaForensicAgent}.
A method tested on such a sample faces far fewer candidates than in a real repository, which probably makes the search easier.
Commits re-collected from GitHub can also differ from those on which a collection was built, because upstream histories change.

We present \system,\footnote{SPFinder~\citep{Zheng2026SPFinderImprovingContext} released a first label file without commit text or a license. The \system changelog counts it as version~1, and the present release is version 2.0.0. PatchHolmes~\citep{Yang2026PatchHolmesAgenticPatch} released the 8,401-CVE label file that \system keeps. This paper releases the collection itself, with a new human label check, corpus checks, reranker, and full-collection agent runs.} a test collection that freezes the default-branch history of the 2,816 repositories of 8,401 CVEs (Fig.~\ref{fig:overview}a).
Each CVE pairs its description from the National Vulnerability Database (NVD) with one or more recorded fix commits, the commits that public databases link to it.
A 5,000-commit cap would shrink the candidates of 4,670 of the 8,401 CVEs (55.59\%), which come from the 631 repositories with more than 5,000 commits.
The frozen archives also keep the 31 of the 8,772 recorded fix commits that GitHub no longer serves and the 12 of the 2,816 repositories that no longer exist.
The release adds Qwen3-Embedding-8B vectors~\citep{Zhang2025Qwen3EmbeddingAdvancing} for 15,394,045 commits, keyword scores, a shortlist of up to 100 candidates per CVE, and the per-CVE outputs of six runs.
With these files, methods can be compared on identical inputs without cloning a repository or encoding a commit, and dense retrieval for 8,375 of the 8,401 queries needs no GPU.

Three methods produce the six archived runs on all 8,401 CVEs (Fig.~\ref{fig:overview}a, Baselines row).
IRCoT~\citep{Trivedi2023InterleavingRetrievalChainofThoughta} is a general baseline in which an LLM alternates retrieval with reasoning.
PatchHolmes~\citep{Yang2026PatchHolmesAgenticPatch}, a recent state-of-the-art method whose authors report that it outperforms IRCoT and the Favia agent~\citep{Storhaug2026FaviaForensicAgent}, works in two phases.
Phase~1 fuses a keyword ranking and a vector ranking of all commits into a shortlist of 100 candidates per CVE, and Phase~2, an LLM agent, reads the candidates through tool calls and submits one.
A new reranker keeps Phase~1 and replaces Phase~2 with a classifier that calls no LLM and is trained on the labels of other repositories.
\system archives IRCoT with two LLMs, PatchHolmes as Phase~1 alone and with the same two LLMs, and the reranker.

The runs set reference results and show where methods can still improve.
PatchHolmes with Qwen3-Coder-30B reaches 64.27\% Recall@1, the share of CVEs whose first answer is a recorded fix, and the reranker reaches 63.11\%.
Both choose from the Phase~1 shortlist, which holds a recorded fix for 93.86\% of CVEs.
Most of their misses therefore come from choosing among strong candidates, a step that \system lets methods compare on identical shortlists.
Recorded commits that are not fixes can explain only a small part of the gap.
Our human label check estimates that 92.28\% of recorded fix commits fix their CVE, and that 95.32\% of CVEs have at least one recorded fix commit that does (Section~\ref{sec:label-validation}).
Long histories add to the difficulty.
On the 4,670 CVEs of repositories with more than 5,000 commits, five of the six runs rank a recorded fix first less often than on the other 3,731 CVEs, by gaps that are unlikely to arise by chance.
For the best run, Recall@1 is 61.01\% against 68.35\%.

Data and code are available at \href{https://doi.org/10.5281/zenodo.23753278}{\nolinkurl{doi:10.5281/zenodo.23753278}}.
Our data are released under CC BY 4.0, except for the parts listed in Section~\ref{sec:availability}, and our code under MIT.
Our contributions:
\begin{enumerate}
\item The frozen corpus: the default-branch history of 2,816 repositories for 8,401 CVEs, with label sources and corpus checks (Section~\ref{sec:collection}).
\item The precomputed files and tools: vectors, keyword scores, the Phase 1 shortlist, six archived runs in the TREC format, a loader, and a scorer that counts any recorded fix as correct (Sections~\ref{sec:collection}, \ref{sec:baselines}, and~\ref{sec:availability}).
\item The human label check: 218 CVE-commit pairs, each labeled independently by two annotators under rules fixed before labeling (Section~\ref{sec:label-validation}).
\item Reference results: six archived runs on all 8,401 CVEs, including PatchHolmes and a new reranker without an LLM, which locate where methods can still improve, namely choosing among shortlisted candidates and searching long histories (Section~\ref{sec:baselines}).
\end{enumerate}

\section{Related Resources}
\label{sec:related}
As Fig.~\ref{fig:overview}b shows, released resources for patch tracing store only part of each repository's history, and none releases vectors or run outputs for all its CVEs.
Fig.~\ref{fig:overview}b leaves out code retrieval benchmarks such as CodeSearchNet~\citep{Husain2020CodeSearchNetChallengeEvaluating} and CoIR~\citep{Li2025CoIRComprehensiveBenchmark}, and bug localization benchmarks such as Bench4BL~\citep{Lee2018Bench4BLReproducibilityStudy}, because they pair natural-language queries with code without linking CVEs to their fixing commits.

No prior resource stores the full history of its repositories (Fig.~\ref{fig:overview}b, Commits stored).
SPFinder and SPectre release commit identifiers without the commits, SPectre for 6,053 CVEs that have several fixing commits~\citep{Zheng2026SPFinderImprovingContext,Zhang2026OneNotEnough}.
VFCFinder takes every commit between two version tags as candidates and releases code and a model, but no data~\citep{Dunlap2024VFCFinderPairingSecurity}.
CVEfixes stores the fixing commits of 5,365 CVEs~\citep{Bhandari2021CVEfixesAutomatedCollection}, and MoreFixes stores 31,883 fixing commits for 26,617 CVEs~\citep{Akhoundali2024MoreFixesLargeScaleDataset}.
PatchFinder ranks its 4,789 CVEs against up to 5,000 random non-fixing commits each, 21.78 million in total.
It releases only the top 100 candidates of each of its 480 test CVEs~\citep{Li2024PatchFinderTwoPhaseApproach}.
CVEVC, released with the Favia agent, comes closest to \system, with 8,283,424 commits on Hugging Face~\citep{Storhaug2026FaviaForensicAgent}.
For each repository, CVEVC keeps every fixing commit plus at most 5,000 random others.

No prior resource releases commit vectors, and released run outputs cover few CVEs (Fig.~\ref{fig:overview}b, Vectors and Run outputs).
CVEVC includes trajectories of the Favia agent for 1,252 of its 11,918 CVEs~\citep{Storhaug2026FaviaForensicAgent}.
PatchFinder's top-100 lists cover its 480 test CVEs, and SPectre releases the outputs of its method and baselines on its 300 evaluation CVEs~\citep{Li2024PatchFinderTwoPhaseApproach,Zhang2026OneNotEnough}.

Commit text, human checks, and data licenses also appear in some prior resources (Fig.~\ref{fig:overview}b, middle columns).
CVEfixes, MoreFixes, and CVEVC ship commit text, the first two under CC BY 4.0, while the CVEVC dataset cards state no license~\citep{Storhaug2026FaviaForensicAgent}.
Two SPectre authors independently labeled the 800 candidate commits of its 300 evaluation CVEs, with a Cohen's kappa of 0.945~\citep{Zhang2026OneNotEnough}. Kappa measures agreement beyond chance, 0 at chance and 1 when perfect~\citep{Cohen1960CoefficientAgreementNominal}.
A study that maps NVD records to their fixing commits finds 1,231 of 1,415 extracted commits (87.00\%) to be fixes in a manual check~\citep{Nguyen2026MappingNVDRecords}.

\section{The \system Collection}
\label{sec:collection}

Sections~\ref{sec:labels} to~\ref{sec:files} follow the Derived row of Fig.~\ref{fig:overview}a from the label set to the shortlist, Section~\ref{sec:label-validation} follows its Human audit row, and Table~\ref{tab:statistics} gives the statistics.

\begin{table}[t]
\caption{Statistics of \system. A pair is a CVE with one of its fix commits.}
\label{tab:statistics}
\centering
{\scriptsize\setlength{\tabcolsep}{3pt}\begin{tabular}{@{}lr@{\hspace{14pt}}lr@{}}
\toprule
\multicolumn{2}{@{}l}{\emph{(a) Queries and labels}} & \multicolumn{2}{l@{}}{\emph{(b) Documents and files}} \\
\midrule
CVEs & 8,401 & Repositories & 2,816 \\
\quad from the SPFinder file & 5,557 & Commits with a vector & 15,394,045 \\
\quad only from the PatchFinder file & 2,844 & Median commits per repository & 1,074 \\
CVE-commit pairs & 9,374 & Repositories over 5,000 commits & 631 \\
Distinct fix commits & 8,772 & Repositories over 10,000 commits & 358 \\
CVEs with several fixes & 612 & Largest repository, \tool{mjg59/linux} & 546,234 \\
CVE id years & 1999 to 2024 & Archives ending by 10 Feb.\ 2025 & 2,815 \\
CVE ids from 2020 on & 4,967 & Archives, compressed & 50.37 GB \\
Query length, median characters & 271 & CVE query vectors & 8,375 \\
\bottomrule
\end{tabular}
}
\end{table}

A run receives a CVE's description as the query, its NVD report with the published date and the affected versions, and the frozen default-branch history of its repository.
It returns commit ids from that history, either as a ranking or as one answer.
For the 612 CVEs with several recorded fix commits, the released scorer counts any of them as correct.
It counts a CVE without an answer, or with an error, as a miss and divides by all CVEs of the evaluated set, which gives runs that fail on different CVEs one shared denominator.
Recall@$k$, which IR toolkits call Success@$k$, is the share of CVEs with a recorded fix among the first $k$ answers.

\subsection{Label Set and Queries}
\label{sec:labels}

The label set merges the label files of two earlier patch-tracing methods, SPFinder and PatchFinder.
For each CVE in the GitHub Advisory Database, SPFinder~\citep{Zheng2026SPFinderImprovingContext} took every commit linked from the advisory's references as a fix commit, the rule of VFCFinder~\citep{Dunlap2024VFCFinderPairingSecurity}.
A referenced commit can also be a test or a version bump, and Section~\ref{sec:label-validation} estimates how often it is the fix.
PatchFinder~\citep{Li2024PatchFinderTwoPhaseApproach} took its labels from two earlier datasets and from patch links crawled from the CVE, NVD, and Snyk databases.
It reports no check beyond removing duplicates.
Of the 10,191 CVEs in the two files, \system keeps 8,401, namely 5,557 of the 5,817 SPFinder CVEs and 2,844 CVEs found only in the PatchFinder file (Table~\ref{tab:statistics}).
A composition audit accounts for the 1,790 excluded CVEs.
For 1,535 of them, the repository has no archive.
For 201, the stored history holds no recorded fix commit, and for 54, the earlier scripts recorded no reason.
PatchHolmes~\citep{Yang2026PatchHolmesAgenticPatch} released the same 8,401-CVE label file.
\system records the source of every label and takes each CVE's NVD description, with a median of 271 characters, as its query.

PatchHolmes evaluated its agent on a working subset of 809 CVEs from 227 repositories~\citep{Yang2026PatchHolmesAgenticPatch}.
A stratified sampler drew these CVEs, grouping repositories by language and size and capping the CVEs per repository.
The release marks this subset, for comparison with the PatchHolmes study, and includes the sampler.

\subsection{Frozen Corpus}
\label{sec:histories}

SPFinder's script cloned each repository and stored the id, date, full message, and diff of every commit reachable from the default branch.
In 2,815 of the 2,816 archives, the latest commit, which bounds the clone date from below, is dated 10 February 2025 or earlier.
Each repository is stored as one compressed archive of JSON files, and the archives take 50.37 GB in total.

Corpus checks parsed every archive and queried GitHub in October 2026 for every recorded fix commit and every repository, and the release README reports their results.
GitHub no longer served 31 of the 8,772 recorded fix commits, and 12 of the 2,816 repositories no longer existed.
The archives keep all of them, and later changes on GitHub cannot alter the collection.

\subsection{Indexes and Shortlist}
\label{sec:files}

The indexes of Fig.~\ref{fig:overview}a are commit vectors and keyword scores.
We encoded the message and diff of every commit, with long diffs shortened to 6,000 characters, and every CVE description with Qwen3-Embedding-8B~\citep{Zhang2025Qwen3EmbeddingAdvancing}.
Built on a Qwen3 LLM, it reads up to 32K tokens, where BERT-based encoders such as e5-base-v2 read 512~\citep{Wang2024TextEmbeddingsWeaklySupervised}.
Its authors report state-of-the-art results on the multilingual and code benchmarks of MTEB.
The release holds vectors for 15,394,045 commits and 8,375 CVE descriptions, together with the encoding code.
For the 227 working-subset repositories, it also holds commit and query vectors of Octen-Embedding-8B~\citep{Team2026OctenSeriesOptimizing}, a fine-tuned version of Qwen3-Embedding-8B that ranked first on RTEB, the retrieval benchmark of MTEB, in January 2026.
Because the two encoders differ only in this fine-tuning, their vectors let users test whether a gain on a general retrieval benchmark carries over to patch tracing.
Keyword scores rank each commit by BM25~\citep{Robertson2009ProbabilisticRelevanceFrameworka} over its message and diff.
Two time signals, weighted as in SPFinder, favor commits dated close to the CVE's reservation and publication dates.
The release keeps up to 100,000 keyword scores per CVE.
The shortlist holds the top 100 commits of each CVE, or every commit of a smaller repository, as ranked by Phase~1 of PatchHolmes~\citep{Yang2026PatchHolmesAgenticPatch}, which fuses the keyword and vector rankings (Section~\ref{sec:runs}).

\subsection{Human Label Check}
\label{sec:label-validation}

\begin{table}[t]
\caption{Human label check of 218 sampled CVE-commit pairs (\%, except kappa). Strict precision is the share of recorded fix commits that fix their CVE. Lenient precision also accepts related commits such as tests, but not a revert of the fix or the commit that introduced the vulnerability. The CVE row counts a CVE as correct when one of its recorded fix commits is. Brackets give 95\% Wilson confidence intervals~\citep{Wilson1927ProbableInferenceLawa} for precision and bootstrap intervals over CVEs for agreement. The last column weights each source by its share of the collection.}
\label{tab:label-validation}
\centering
{\scriptsize\setlength{\tabcolsep}{3pt}\begin{tabular}{@{}lccc@{}}
\toprule
 & SPFinder & PatchFinder only & Collection \\
 & 100 CVEs, 118 pairs & 100 CVEs, 100 pairs & weighted \\
\midrule
Strict precision & 91.53 [84.73, 95.46] & 94.00 [87.52, 97.22] & 92.28 [87.42, 95.36] \\
Lenient precision & 98.31 [94.03, 99.53] & 97.00 [91.55, 98.97] & 97.91 [95.02, 99.14] \\
CVEs with a correct fix & 96.00 [90.16, 98.43] & 94.00 [87.52, 97.22] & 95.32 [91.37, 97.51] \\
\midrule
Raw agreement & \multicolumn{3}{c}{95.41 [92.45, 97.80]} \\
Cohen's kappa & \multicolumn{3}{c}{0.6678 [0.4256, 0.8392]} \\
\bottomrule
\end{tabular}
}
\end{table}

The Human audit row of Fig.~\ref{fig:overview}a shows that most recorded fix commits are real fixes.
Two annotators checked 218 sampled CVE-commit pairs, and the check estimates that 92.28\% of recorded fix commits fix their CVE (Table~\ref{tab:label-validation}).
At the level of CVEs, an estimated 95.32\% have at least one recorded fix commit that does.

We sampled 100 CVEs from each label source, because the two sources were built in different ways.
The 200 CVEs give 218 pairs, one per recorded fix commit.
Two of the authors labeled every pair independently, in shuffled order and without a language model, following a written guideline and analysis rules fixed before labeling.
Each saw the CVE description, the NVD report, the commit message, and the diff.
Each pair received one of four labels.
\begin{itemize}
\setlength{\itemsep}{0pt}
\item \textsc{Fix}: the commit removes or reduces the vulnerability, alone, as a necessary part of a fix spread over several commits, or as a backport.
\item \textsc{Related}: the commit is connected to the vulnerability without removing it, for example as a test, a version bump, a merge, a revert of the fix, or the commit that introduced the vulnerability.
\item \textsc{Unrelated}: the annotator saw no connection between the commit and the vulnerability.
\item \textsc{Cannot Tell}: the available information did not allow a decision. No pair received this label.
\end{itemize}

The annotators gave the same label to 95.41\% of the pairs, and the same label and kind of related commit to 206 of the 218.
An author who labeled no pair settled the other 12 without seeing the label source.
Cohen's kappa~\citep{Cohen1960CoefficientAgreementNominal}, which discounts the agreement expected by chance, is 0.67.
Kappa is lower than raw agreement because nearly all pairs are fixes, and chance alone would then give high agreement.

Strict precision counts only \textsc{Fix} labels.
On the collection, it is 92.28\%, with a 95\% confidence interval of 87.42\% to 95.36\%.
An interval built this way would contain the true value in about 95 of 100 repetitions of the check.
Lenient precision, which also accepts related commits such as tests, is 97.91\%.
Of the 16 sampled commits that are not fixes, 12 are related, such as 3 tests and 3 merges, and 4 are unrelated.
The release includes the guideline and both annotators' labels and notes for re-adjudication.

\section{Baseline Experiments}
\label{sec:baselines}

The Baselines row of Fig.~\ref{fig:overview}a shows the three methods behind the six archived runs, and Table~\ref{tab:baselines} lists the runs in the same order.
Because every run covers all 8,401 CVEs, a new method can be compared with all six after one run of its own.
The runs show where methods still fail, namely in choosing among shortlisted commits and in searching long histories.

\subsection{Baseline Runs}
\label{sec:runs}

IRCoT~\citep{Trivedi2023InterleavingRetrievalChainofThoughta} is a general baseline in which an LLM alternates retrieval with step-by-step reasoning.
It retrieves from its own e5-base-v2 index~\citep{Wang2024TextEmbeddingsWeaklySupervised}, built over the frozen commits and not included in the release.
The PatchHolmes study ran IRCoT through FlashRAG~\citep{Jin2025FlashRAGModularToolkit} on all CVEs, with Qwen3-235B-A22B-Instruct-2507 (Qwen3-235B) and with Qwen3-Coder-30B-A3B-Instruct (Qwen3-Coder-30B)~\citep{Yang2025Qwen3TechnicalReporta}.
We rescored both runs with the released scorer.

PatchHolmes~\citep{Yang2026PatchHolmesAgenticPatch}, a recent method for patch tracing, works in two phases.
Phase~1 fuses the keyword ranking and the vector ranking of Section~\ref{sec:files} by reciprocal rank fusion~\citep{Cormack2009ReciprocalRankFusion} and keeps the top 100 commits of each CVE, which form the released shortlist.
Phase~2, the PatchHolmes agent, lets an LLM read the shortlisted commits through tool calls and submit one of them.
We ran Phase~1 alone, whose ranking serves as a retrieval baseline, and both phases with each LLM.

The reranker, new in this paper, keeps Phase~1 and replaces the agent with a gradient-boosted tree classifier that calls no LLM and runs on a CPU.
Its features come only from the released files, among them the Phase~1 ranks, the days between the commit and the CVE publication, and the counts of changed files and lines.
We trained and scored it by five-fold cross-validation grouped by repository, in which each repository, with all its CVEs, falls into exactly one fold.
For each fold, a model trained on the shortlisted commits of the other four folds, each labeled by whether it is a recorded fix, ranked the shortlists of the fold's CVEs.
No CVE is therefore scored by a model trained on its own repository.
The release includes the reranker's rankings and scripts and the fold of every repository, which we recommend for any learned method.

\subsection{Results}
\label{sec:results}

\begin{table}[t]
\centering
\caption{Archived runs scored by the released scorer (\%), in the order of the Baselines row of Fig.~\ref{fig:overview}a. PatchHolmes rows with an LLM run both phases. Panel (b) gives Recall@1 by subset, with the number of CVEs in parentheses. Gap is Recall@1 on the smaller repositories minus that on the larger ones, in points, with a 95\% interval from a bootstrap over repositories. A slash marks a ranking measure that single-answer runs cannot have. No answer counts CVEs without an answer or with an error.}
\label{tab:baselines}
{\scriptsize
\emph{(a) All 8,401 CVEs}\par\smallskip
\begin{tabular*}{0.84\textwidth}{@{\extracolsep{\fill}}lrrrrrr@{}}
\toprule
 & \multicolumn{4}{c}{Recall@$k$} & & No answer \\
\cmidrule(lr){2-5}
Run & 1 & 5 & 10 & 100 & MRR@100 & (CVEs) \\
\midrule
\multicolumn{7}{@{}l}{IRCoT} \\
\hspace{0.5em}Qwen3-235B & 31.20 & / & / & / & / & 483 \\
\hspace{0.5em}Qwen3-Coder-30B & 32.09 & / & / & / & / & 209 \\
\multicolumn{7}{@{}l}{PatchHolmes} \\
\hspace{0.5em}Phase 1 only & 34.95 & 68.85 & 79.04 & 93.86 & 49.80 & 0 \\
\hspace{0.5em}Qwen3-235B & 63.58 & / & / & / & / & 767 \\
\hspace{0.5em}Qwen3-Coder-30B & 64.27 & / & / & / & / & 105 \\
New reranker, no LLM & 63.11 & 86.05 & 89.83 & 93.86 & 73.11 & 0 \\
\bottomrule
\end{tabular*}
\par\medskip
\emph{(b) Recall@1 by subset}\par\smallskip
\begin{tabular*}{\textwidth}{@{\extracolsep{\fill}}lrrrrrc@{}}
\toprule
 & \multicolumn{2}{c}{Label source} & Working & \multicolumn{3}{c}{Repository commits} \\
\cmidrule(lr){2-3}\cmidrule(l){5-7}
Run & SPFinder & PatchFinder only & subset & $>$5,000 & $\leq$5,000 & Gap [95\% interval] \\
 & (5,557) & (2,844) & (809) & (4,670) & (3,731) & (points) \\
\midrule
\multicolumn{7}{@{}l}{IRCoT} \\
\hspace{0.5em}Qwen3-235B & 30.75 & 32.07 & 30.53 & 26.60 & 36.96 & 10.37 [6.20, 14.55] \\
\hspace{0.5em}Qwen3-Coder-30B & 31.91 & 32.45 & 31.77 & 27.37 & 38.01 & 10.64 [6.53, 14.61] \\
\multicolumn{7}{@{}l}{PatchHolmes} \\
\hspace{0.5em}Phase 1 only & 32.95 & 38.85 & 34.98 & 31.82 & 38.86 & 7.04 [2.62, 10.91] \\
\hspace{0.5em}Qwen3-235B & 63.87 & 63.01 & 61.31 & 60.15 & 67.86 & 7.71 [2.21, 13.79] \\
\hspace{0.5em}Qwen3-Coder-30B & 63.90 & 64.98 & 63.16 & 61.01 & 68.35 & 7.34 [1.41, 13.72] \\
New reranker, no LLM & 61.11 & 67.02 & 64.40 & 62.57 & 63.79 & 1.22 [$-$3.89, 6.81] \\
\bottomrule
\end{tabular*}
}
\end{table}

\paragraph{Main Results.}
PatchHolmes with Qwen3-Coder-30B reaches the highest Recall@1, 64.27\% (Table~\ref{tab:baselines}a), although its Phase~1 shortlist contains a recorded fix for 93.86\% of CVEs (Recall@100).
Most misses therefore come from selecting the fix within the shortlist.
Recorded commits that are not fixes can explain only a small part of this gap, because the label check estimates that 95.32\% of CVEs have at least one recorded fix commit that fixes them (Table~\ref{tab:label-validation}).

McNemar's exact test, a paired test of whether two runs differ on the same CVEs, cannot separate the two agent runs at the 0.05 level (p~=~0.0865).
The test looks only at the CVEs that exactly one of the two runs answers correctly.
A small p means that these CVEs would be unlikely to split this unevenly if both runs were equally accurate.
The agent with Qwen3-235B leaves 767 CVEs unanswered or failed, against 105 with Qwen3-Coder-30B.
On the CVEs that each agent answers, the Qwen3-235B agent is right more often.
The lead of the Qwen3-Coder-30B agent on all CVEs therefore comes from answering more CVEs.

The reranker reaches 63.11\% without an LLM.
On the same shortlist, it raises Recall@5 from 68.85\% for Phase~1 alone to 86.05\%, and MRR@100 from 49.80\% to 73.11\%.
The paired test cannot separate it from the Qwen3-235B agent (p~=~0.3889), but the Qwen3-Coder-30B agent scores higher than the reranker (p~=~0.0221).
IRCoT reaches 31.20\% with Qwen3-235B and 32.09\% with Qwen3-Coder-30B, below the 34.95\% of Phase~1 alone.
On the 809-CVE working subset of Section~\ref{sec:labels}, the three best runs reach 61.31\% to 64.40\%.
The PatchHolmes study reports 59.95\% for its agent with Qwen3-235B on this subset, from a separate run scored against the complete label string~\citep{Yang2026PatchHolmesAgenticPatch}.

\paragraph{Results by Label Source.}
The order of two strong runs can depend on the label source of Section~\ref{sec:labels}.
Phase~1 and the reranker score higher on the CVEs found only in the PatchFinder file than on the SPFinder CVEs, while the agent runs score about the same on both (Table~\ref{tab:baselines}b).
The reranker therefore beats the Qwen3-235B agent on the PatchFinder-only CVEs, 67.02\% against 63.01\%, but loses to it on the SPFinder CVEs, 61.11\% against 63.87\% (p~<~0.0001 each).
We recommend reporting results on all 8,401 CVEs and per source.
We ran 16 paired tests, four pairs of runs on each of four subsets, and report 5 without correction, the three above and these two.
A Bonferroni correction compares each p with 0.05/16, which keeps the chance of any false finding among the 16 tests at most 5\%.
Of the 5 reported tests, only the two label-source gaps pass it.

\paragraph{Results by Repository Size.}
Five of the six runs rank a recorded fix first less often on the 4,670 CVEs of repositories with more than 5,000 commits than on the other 3,731 (Table~\ref{tab:baselines}b).
For the Qwen3-Coder-30B agent, Recall@1 is 61.01\% against 68.35\%, a gap of 7.34 points.
Because CVEs of one repository tend to succeed or fail together, we redrew whole repositories with replacement, 10,000 times, a bootstrap that gives a 95\% interval for each gap.
Over many repetitions of this analysis, about 95\% of intervals built this way would contain the true gap.
For the five runs, the interval excludes zero, which makes their gaps unlikely to arise by chance.
For the reranker, the gap of 1.22 points, 62.57\% against 63.79\%, has an interval from $-$3.89 to 6.81 points, which includes zero.

\section{Known Limitations}
\label{sec:limitations}

\paragraph{Incomplete Labels.}
A database may link one fix of a CVE and miss others, as SPectre shows for CVEs with several fixing commits~\citep{Zhang2026OneNotEnough}.
Recall@1 can err in both directions, because an unrecorded fix scores as a miss and a recorded commit that is not a fix as a hit.
The human label check measures precision only.
Results may not transfer to CVEs without a linked fix, because every CVE in \system has one.

\paragraph{Branch Scope.}
Because the archives hold the default branch only, a fix that exists only on another branch is absent.
For 201 excluded CVEs, the stored history holds no recorded fix commit, possibly because the fix is on another branch.

\paragraph{Skew by Repository, Year, and Query Language.}
Results may not hold evenly across projects and periods, because the CVEs are spread unevenly.
The TensorFlow repository alone holds 407 CVEs, while 1,885 of the 2,816 repositories hold one CVE each.
More than half of the CVEs, 4,967 of 8,401, have an id from 2020 or later, and every CVE description is in English.
With the subset option of the scorer and the label source of every CVE, users can report results per source, per period, or averaged over repositories.

\paragraph{Possible Memorization.}
The advisories that link the CVEs to their fixes were public before Qwen3-235B and Qwen3-Coder-30B were released.
An LLM may therefore recall a link instead of finding it, which would raise the Recall@1 of the agent and IRCoT runs.
The Qwen3-Embedding-8B vectors may carry the same effect, because their encoder is built on a Qwen3 LLM (Section~\ref{sec:files}).
We have not measured this effect, which the planned yearly updates can measure (Section~\ref{sec:conclusion}).

\section{Availability, License, Ethics, and Maintenance}
\label{sec:availability}

\paragraph{Two Hosts.}
The Released row of Fig.~\ref{fig:overview}a groups the files by host.
The Zenodo record, \href{https://doi.org/10.5281/zenodo.23753278}{\nolinkurl{doi:10.5281/zenodo.23753278}}, holds 121.03 MB of files, namely the labels, subset files, shortlist, run outputs, human label check, corpus-check results, code, loader, scorer, and TREC files.
The Hugging Face dataset, \url{https://huggingface.co/datasets/guanqun-yang/GitHubAD}, holds 216.31 GB at the revision tag v2.0.0, namely the commit archives, the vectors, the keyword scores, and every file that quotes commit text.
The Zenodo record lists the SHA-256 checksum of every Hugging Face file.
Both hosts serve every file without an account.
The DOI names a permanent record, and the tag pins the revision that this paper describes.

\paragraph{Loader, Scorer, and TREC Files.}
The loader reads labels, commits, vectors, keyword scores, the shortlist, and run outputs.
The release README walks through loading the files, ranking the commits of a repository on a CPU, and scoring a run.
In the scorer check of Fig.~\ref{fig:overview}a, the scorer reproduces every Recall, MRR, and no-answer value of Table~\ref{tab:baselines} from the archived run files.
Without our code, ir-measures~\citep{MacAvaney2022StreamliningEvaluationIrmeasures} reproduces every Recall and MRR value of Table~\ref{tab:baselines} from the TREC qrels and run files, with its Success@$k$ and RR@100 measures.
A CVE missing from a run counts as 0.

\paragraph{Intended Uses.}
The Use lines of Fig.~\ref{fig:overview}a name the main uses of the release.
First-stage retrieval methods can rank every commit of a repository from the archives and vectors on a CPU, without cloning or encoding.
Rerankers and agents can start from the Phase~1 shortlist and be compared on identical candidates with the four runs built on it.
The label sources, the human label check, and the subset files support studies of label noise and reports per source, per repository size, or per license group.

\paragraph{A Four-Part License.}
Our labels, vectors, scores, run outputs, and documentation are released under CC BY 4.0, and our code under MIT.
The labels taken from PatchFinder are marked per CVE, credited to its authors, and keep GPL-3.0, the license of the PatchFinder repository.
The commits keep the license of their source repository, which the release records as GitHub detected it in October 2026.
Of the 2,816 repositories, 1,759 carry a permissive license, 314 a copyleft license, and 6 another recognized license.
For the other 737, GitHub recognizes no license.
We follow CVEfixes, MoreFixes, and PatchFinder, which also redistribute commit content without filtering repositories by license~\citep{Bhandari2021CVEfixesAutomatedCollection,Akhoundali2024MoreFixesLargeScaleDataset,Li2024PatchFinderTwoPhaseApproach}.
Users who need clear terms can restrict experiments to the 6,222 CVEs of the 2,079 repositories with a recognized license, listed in a subset file.

\paragraph{Ethics of Public Commit Data.}
\system discloses no new vulnerability, because every commit was public on GitHub and every CVE is published.
A commit record holds the commit id, date, message, and diff, without the author and committer fields of git.
But messages and diffs can contain names and email addresses, as in sign-off lines.
We distribute messages and diffs as stored and only on Hugging Face, because Zenodo lets authors edit the files of a published record only within 30 days.
On Hugging Face, we can remove files from every revision ourselves.
Any named person or repository owner can ask us to remove commits.
We then remove the messages and diffs of these commits from the next version and from every earlier revision, and the next changelog lists each removal.
A removal changes the checksums of the affected files.
The annotators and the adjudicator are authors and the only human participants.

\paragraph{Versioned Maintenance.}
Each release gets a version number, its own Zenodo DOI, and a changelog.
Once a year, we plan to reread the advisory databases, add new CVEs, and rerun the corpus checks of fix commits, archives, and licenses.
Users can propose label changes by email or on the Hugging Face discussion page.

\section{Conclusion}
\label{sec:conclusion}

\system freezes the default-branch history of 2,816 repositories for 8,401 CVEs and adds vectors, keyword scores, the Phase 1 shortlist, and six archived runs.
Patch-tracing methods can thus be compared on identical inputs.
The human label check estimates that 92.28\% of recorded fix commits fix their CVE.

The task remains open.
The best run ranks a recorded fix first for 64.27\% of CVEs, although its shortlist holds one for 93.86\%.
Most runs also fail more often in repositories with more than 5,000 commits, where a 5,000-commit cap would shrink the candidates.
Because every input is frozen and every run is archived, a new method needs a single run to be compared with all six.
The planned yearly releases will add CVEs published after the release of the tested models.
Later versions of \system can then measure how much of an LLM's Recall@1 comes from memorizing public fix links instead of searching the history.

\begin{credits}
\subsubsection{\discintname}
The authors have no competing interests to declare that are relevant to the content of this article.
\end{credits}

\end{document}